\documentclass{article}

\usepackage{PRIMEarxiv}

\usepackage[utf8]{inputenc} 
\usepackage[T1]{fontenc}    
\usepackage{hyperref}       
\usepackage{url}            
\usepackage{booktabs}       
\usepackage{amsfonts}       
\usepackage{nicefrac}       
\usepackage{microtype}      
\usepackage{lipsum}
\usepackage{fancyhdr}       
\usepackage{graphicx}       
\graphicspath{{media/}}     

\usepackage{dirtytalk}
\usepackage{amssymb}
\usepackage{amsmath}
\usepackage{color, soul}
\usepackage{algorithm}
\usepackage{algorithmic}
\usepackage[english]{babel}
\usepackage{subcaption}
\usepackage{listings}
\usepackage{mathtools}
\usepackage{times}

\title{
Neural Energy Pumping-Damping: \\ Underactuated Orbital Stabilisation With Approximate Matching
}
\author{
  Owen M. Brook, Andrew Wynn, Urban Fasel \\
  Department of Aeronautics \\
  Imperial College London \\
}
\begin{document}
\maketitle

\begin{abstract}
Orbital stabilisation, the task of achieving stable periodic behaviour, is central to many systems from electric motors to walking robots.
This task is particularly challenging when underactuated, where conventional controllers often cancel nonlinearities. Analytical energy pumping-damping (EPD) avoids this cancellation through an energy-based structure but requires solving partial differential equations, the matching conditions, which typically admit  solutions only under restrictive assumptions.
Learning-based control increasingly embeds structure for reliability, offering a way to relax these analytical requirements.
We propose neural energy pumping-damping (NEPD), a passivity-inspired approach where neural networks learn approximate matching solutions within a partitioned port-Hamiltonian form, enforcing the EPD structure everywhere by construction. This structure promotes periodicity, gives controllers interpretable as energy pumping and damping, and allows convergence rates to be retuned post-training. 
NEPD converges beyond the training region on a cart-pole and induction motor, and even stabilises a Pendubot orbit defined by a virtual holonomic constraint, where exact matching is not possible off orbit. Stable periodic behaviour can thus be learned with interpretable, port-Hamiltonian structure, even with approximate matching.

\end{abstract}


\section{Introduction}
\label{sec:intro}
Many systems, from electric motors and walking robots to spacecraft in orbit, are required to sustain periodic behaviours. 
For such systems, the control task is naturally posed as orbital stabilisation: making the periodic motion attractive, so the system returns to it after a perturbation, rather than tracking a time-dependent trajectory.
This becomes considerably harder for underactuated systems, common in legged robots and aircraft for example, where the available actuators cannot influence some states directly.
Traditional controllers typically cancel nonlinearities outright, making them sensitive to model mismatch.  
Recent learning-based control increasingly embeds structure to obtain reliable controllers, from predictive controllers that learn uncertain dynamics within safety constraints \cite{hewing2020learning} to learned controllers that certify stability by construction \cite{tsukamoto2021contraction}.
We propose neural energy pumping-damping (NEPD), which learns approximate solutions to the matching conditions of a passivity-based orbital controller within an interpretable energy-based structure, and show that it stabilises orbits even when exact matching is not possible.

For underactuated mechanical systems, a standard approach is to specify the orbit through a virtual holonomic constraint (VHC), a geometric relation between the configuration (position) variables \cite{shiriaev_constructive_2005}.
A unique control input renders the resulting manifold invariant, which defines a family of periodic orbits, one for each level of a conserved energy-like quantity.
The manifold is typically made attractive by input–output linearisation of the constraint error \cite{maggiore_virtual_2013}, as in hybrid zero dynamics for bipedal walking \cite{westervelt_feedback_2018}, and a particular orbit is then selected, for instance by impulsive inputs on a Poincaré section \cite{kant_orbital_2020} or dynamic constraint \cite{mohammadi_dynamic_2018}. Alternatively, transverse linearisation  uses the VHC only to select a specific orbit, stabilising it through partial feedback linearisation \cite{shiriaev_constructive_2005, freidovich_periodic_2008}.

Both of these routes partly cancel the nonlinear dynamics; passivity-based control (PBC) instead shapes the system’s energy, so the closed loop retains an interpretable port-Hamiltonian form \cite{ortega_passivity-based_1998}.
Interconnection and damping assignment PBC (IDA-PBC) shapes energy to assign an equilibrium and damping to stabilise it \cite{ortega_interconnection_2004}; energy pumping-damping (EPD) extends this to orbits, pumping energy in below a target level and damping it out above \cite{yi_orbital_2020}.
EPD partitions the state into oscillating and regulated states, available directly or supplied by a VHC. For underactuated systems, both methods require solving partial differential equations, the matching conditions, the matching conditions, typically requiring restrictive assumptions. Neural networks have recently learned these solutions for IDA-PBC \cite{sanchez-escalonilla_robust_2024}.

Learning has also been combined with energy-based structure for periodic tasks, inducing efficient oscillations in fully actuated systems with neural approximators \cite{wotte2023discovering} and extending IDA-PBC to the discovery of periodic behaviours with sparse neural ODEs \cite{botteghi2025interconnection}. In both, periodicity is encouraged through the loss rather than the structure, so the learned oscillations require a separate stabilising controller or remain near-periodic, respectively. 
We propose to learn solutions to the EPD matching conditions instead, building periodicity into the structure; however, any learned solution is approximate, so EPD's stability guarantees cannot apply directly.
For static-VHC tasks, exact matching is unattainable away from the target orbit: the EPD partition requires the manifold to remain invariant, yet the input that achieves this is unique, leaving no freedom to pump or damp energy \cite{mohammadi_dynamic_2018}. 
Rather than impose exact matching, a stringent requirement at every state, the challenge is to ensure the EPD structure by construction, satisfy the matching conditions approximately, and show this still yields stabilising controllers.

Our method, NEPD, parametrises the EPD target dynamics with neural networks in port-Hamiltonian form, so periodicity is built into the architecture rather than the loss, the learned controller is interpretable as energy pumping and damping, and its convergence rate can be retuned after training. We validate NEPD against analytical EPD \cite{yi_orbital_2020} on two tasks posed without a VHC, cart-pole oscillations and an induction motor, where the learned controllers converge to the target orbit from initial conditions outside their training region. On a static-VHC Pendubot orbit, the learned controller reproduces the VHC holding input on the target orbit by construction, and the matching residual vanishes as trajectories converge. NEPD thus offers a middle ground between a formal convergence certificate and empirical convergence: matching is approximate, with the residual acting as a perturbation of the target dynamics \cite{sanchez-escalonilla_robust_2024}, but local stability is verified through Floquet multipliers and convergence empirically beyond the training region.

\section{Background}
\label{sec: Background}

\subsection{Port-Hamiltonian Systems and IDA-PBC}
We express controlled dynamical systems in port-Hamiltonian (pH) form, $\dot x = \big(J(x) - R(x)\big)\nabla H(x) + g(x)\,u$, with state $x \in \mathbb{R}^n$, input $u \in \mathbb{R}^m$, energy (Hamiltonian) $H:\mathbb{R}^n \to \mathbb{R}$ with gradient $\nabla H := (\partial H/\partial x)^\top$, interconnection matrix $J = -J^\top$, dissipation matrix $R = R^\top \succeq 0$ ($\succeq0$ denotes positive semi-definite), and input matrix $g(x) \in \mathbb{R}^{n\times m}$.
Along solutions, $\dot{H} = -\nabla H^\top R\, \nabla H + y^\top u \le y^\top u$ with output $y := g^\top \nabla H$, so when $H$ is bounded from below the system is \emph{passive}: its energy can increase only through the power $y^\top u$ supplied at the input \cite{ortega_passivity-based_1998}.

Consider a control-affine system
\begin{equation}
    \dot{x} = f(x) + g(x) u,
    \label{eq: control affine}
\end{equation}
with $m < n$ and $g$ full column rank. We call the system \textit{underactuated} when the input cannot independently set every component of $\dot x$ beyond the kinematic identities, as for a mechanical system with fewer actuators than degrees of freedom.
Interconnection and damping assignment PBC (IDA-PBC) \cite{ortega_stabilization_2002} seeks a feedback $u$ such that the closed loop takes the pH form
\begin{equation}
  \dot{x} = \big(J_d(x) - R_d(x)\big)\nabla H_d(x) =: f_d(x),
  \label{eq:target}
\end{equation}
with designer-chosen $J_d = -J_d^\top$, $R_d = R_d^\top \succeq 0$, and desired energy $H_d$ having a strict minimum at the target equilibrium $x^\star$.
With $g^\perp(x) \in \mathbb{R}^{(n-m)\times n}$ a full-rank left annihilator of $g$ ($g^\perp g = 0$), \eqref{eq: control affine} can equal \eqref{eq:target} only if the components of the dynamics that the input cannot reach agree,
\begin{equation}
  g^\perp(x)\big[f(x) - f_d(x)\big] = 0 ,
  \label{eq:matching}
\end{equation}
known as the matching conditions, a set of $n-m$ partial differential equations in $J_d$, $R_d$ and $H_d$. When they hold, the feedback
\begin{equation}
    u = \big[g^\top(x) g(x)\big]^{-1}g^\top(x) \big(f_d(x) - f(x)\big)
    \label{eq: u general}
\end{equation}
yields \eqref{eq:target}, so the design problem reduces to finding $J_d$, $R_d$ and $H_d$ that satisfy \eqref{eq:matching}.

\subsection{Energy Pumping-Damping for Orbital Stabilisation}
\label{sec: EPD Theory}
EPD keeps the target \eqref{eq:target}, matching conditions \eqref{eq:matching} and control law \eqref{eq: u general}, but relaxes $R_d \succeq 0$ so that $R_d$ can change sign, pumping energy in or damping it out according to the state's position relative to the target orbit \cite{yi_orbital_2020}.
The state is partitioned as $x := \mathrm{col}(x_p, x_\ell)$ into oscillating states $x_p \in \mathbb{R}^2$ (e.g. position and velocity pair) and regulated states $x_\ell \in \mathbb{R}^{n-2}$, with $J_d$ and $R_d$ partitioned conformally into blocks $(\cdot)_{pp} \in \mathbb{R}^{2\times 2}$, $(\cdot)_{p\ell}$, $(\cdot)_{\ell p}$ and $(\cdot)_{\ell\ell}$, and the desired energy decomposed as $H_d(x) = H_p(x_p) + H_\ell(x_\ell)$, where $H_p$ and $H_\ell$ have isolated minima at $x_p^\star$ and $x_\ell^\star$.
The target orbit is a level set of $H_p$ with the regulated states at their minimum, $\mathcal{A} := \mathcal{C} \times \{x_\ell^\star\}$ with $\mathcal{C} := \{x_p \mid \Phi(x_p) = 0\}$ and $\Phi(x_p) := H_p(x_p) - H_p^\star$, where $H_p^\star > \min H_p$ is the target energy level and $\nabla\Phi \neq 0$ on $\mathcal{C}$.

Following \cite{yi_orbital_2020}, the pumping-damping behaviour is imposed through the structure of $R_d$ and $J_d$:
\begin{equation}
  R_d(x) = \mathrm{diag}\big(R_{pp}(x),\, R_{\ell\ell}(x_\ell)\big),
  \qquad R_{\ell\ell}(x_\ell) \succeq 0,
  \label{eq:Rblock}
\end{equation}
with the pumping-damping condition
\begin{equation}
  R_{pp}(x)\,\Phi(x_p) \succeq 0,
  \qquad
  R_{pp}(x) = 0 \;\Leftrightarrow\; \Phi(x_p) = 0,
  \label{eq:pumpdamp}
\end{equation}
while $J_d = -J_d^\top$ ensures no exchanges energy between the partitions and keeps trajectories moving along the orbit,
\begin{equation}
  \nabla^\top H_p(x_p)\, J_{p\ell}(x) = 0,
  \qquad
  j_{12} \neq 0,
  \label{eq:energycut}
\end{equation}
where $j_{12}$ is the off-diagonal entry of $J_{pp}$.
Under this structure and further technical assumptions (H3 and H5 in \cite{yi_orbital_2020}), $\mathcal{A}$ is asymptotically orbitally stable.
The structure also makes the target dynamics interpretable: since $J_{pp}$ is skew-symmetric, \eqref{eq:Rblock} and \eqref{eq:energycut} give
\begin{equation}
  \dot{H}_p = -\nabla H_p^\top R_{pp}\, \nabla H_p,
  \qquad
  \dot{H}_\ell = -\nabla H_\ell^\top R_{\ell\ell}\, \nabla H_\ell \le 0 ,
  \label{eq:energybalance}
\end{equation}
so by \eqref{eq:pumpdamp}, $H_p$ increases below the target level ($\Phi < 0$), decreases above it, and is conserved on the orbit, while the regulated states dissipate energy towards $x_\ell^\star$.
EPD therefore requires coordinates in which the oscillating states carry an energy $H_p$ whose level sets are the desired orbits.

\subsection{Virtual Holonomic Constraints}
\label{sec:VHC}
For underactuated mechanical systems, such coordinates can be supplied by a virtual holonomic constraint (VHC) \cite{shiriaev_constructive_2005, maggiore_virtual_2013}. Consider generalised coordinates $q = \mathrm{col}(q_a, \theta)$, with actuated coordinates $q_a$ and a single unactuated coordinate $\theta \in \mathbb{R}$.
A VHC is a relation $q_a = \varphi(\theta)$ imposed by feedback, defined by hand or generated through optimisation \cite{otsason_virtual_2023}, with constraint error $\rho := q_a - \varphi(\theta)$ and constraint manifold $\mathcal{M} := \{(q, \dot q) \mid \rho = 0,\ \dot\rho = 0\}$.
For a regular VHC, the input enters the constraint dynamics, $\ddot\rho = f_{\dot\rho}(x) + g_{\dot\rho}(x)\,u$ with $g_{\dot\rho} \neq 0$ on $\mathcal{M}$, so a unique holding input
\begin{equation}
  u^\star(\theta,\omega) = -\left.\frac{f_{\dot\rho}(x)}{g_{\dot\rho}(x)}\right|_{\rho = \dot\rho = 0}
  \label{eq:holding}
\end{equation}
keeps the state on $\mathcal{M}$, where the motion is described by the unactuated coordinate alone. With $\omega := \dot\theta$, these reduced dynamics take the form $\dot\omega = \Psi_1(\theta) + \Psi_2(\theta)\,\omega^2$, with $\Psi_1, \Psi_2$ determined by the model and $\varphi$, and conserve the energy-like quantity
\begin{equation}
  E(\theta, \omega) = \tfrac{1}{2} M(\theta)\,\omega^2 + V(\theta),
  \qquad
  M(\theta) := e^{-2\int_0^\theta \Psi_2(s)\,ds},
  \quad
  V(\theta) := -\int_0^\theta \Psi_1(s) M(s)\,ds
  \label{eq:reduced_energy}
\end{equation}
\cite{shiriaev_constructive_2005, mohammadi_dynamic_2018}. Each level set of $E$ is a closed orbit, so $\mathcal{M}$ contains a family of periodic orbits, one per energy level, and taking $x_p = (\theta, \omega)$ with $H_p = E$, and $x_\ell = (\rho, \dot\rho)$ with $x_\ell^\star = 0$, gives exactly the partition required by EPD \cite[Remark~5]{yi_orbital_2020}.
The holding input, however, neither makes $\mathcal{M}$ attractive nor selects one of its orbits, each of which is only neutrally stable. The VHC thus specifies the task, and a separate feedback must make the chosen orbit attractive; here NEPD provides it, both for tasks posed directly in partitioned coordinates (\S\ref{sec:cartpole} \S\ref{sec:im}) and for a task posed through a VHC (\S\ref{sec:pendubot}).

\section{Neural Energy Pumping-Damping}
We learn $J_d$, $R_d$ and $H_d$ with neural networks whose outputs are assembled so that the EPD structure \eqref{eq:Rblock}--\eqref{eq:energycut} holds for any choice of weights, approximating a solution to the matching conditions \eqref{eq:matching}.
Training therefore only has to reduce the matching residual and bring trajectories to the target orbit; no penalty terms are needed to enforce the structure or to promote periodicity. The stability of each trained controller is then verified directly.

\subsection{Specifying the target orbit}
\label{sec:orbitspec}
NEPD requires a model of the plant, through $f$ and $g$, and a description of the target orbit, which can be given in one of two ways:
\begin{enumerate}
    \item Through the loss, for example by its amplitude (\S\ref{sec:cartpole}). $H_p$ is then learned, and its target level $H_p^\star$ is an arbitrary constant: training shapes $H_p$ so that the level set $H_p = H_p^\star$ becomes the target orbit.
    \item Through the structure, by prescribing $H_p$ so that the orbit is the set $\Phi(x_p) = 0$ by construction; $H_p$ may be chosen by the designer or supplied by the task, as the conserved quantity of a VHC (\S\ref{sec:VHC}).
\end{enumerate}
In either case periodicity comes from the structure, since every regular level set of $H_p$ is a closed orbit, and the loss at most selects which one.
This choice also determines what else is learned. Whenever the state contains a position $q$ and its velocity $v = \dot q$, the plant satisfies the kinematic row $\dot q = v$ whatever the input, and the target dynamics must reproduce it. Since this row contains no dissipation, its entries in $R_d$ are always set to zero. If the Hamiltonian is prescribed with a velocity term $\tfrac{1}{2}c(q)\,v^2$, the row is matched exactly by setting the entry of $J_d$ linking $q$ and $v$ to $1/c(q)$ and its remaining entries to zero; for the VHC energy \eqref{eq:reduced_energy}, this gives $j_{12} = 1/M(\theta)$. When the Hamiltonian is learned, these entries are learned with the rest of the structure, and the row is satisfied only approximately.

\subsection{Architecture}
\label{sec:arch}
Each of $H_p$, $H_\ell$, $R_{pp}$, $R_{\ell\ell}$ and $J_d$ is built from a network $N_X(\,\cdot\,; w_X)$ with weights $w_X$, a multilayer perceptron with two hidden $\tanh$ layers. Throughout, entries fixed by the kinematics (\S\ref{sec:orbitspec}) are not learned.
We take each block in turn, stating the condition from \S\ref{sec: EPD Theory} that it must satisfy and the construction that guarantees it.

\paragraph{Hamiltonians.}
$H_p$ and $H_\ell$ must have isolated minima at $x_p^\star$ and $x_\ell^\star$. When $H_p$ is learned, we write it as the squared error $e_p := x_p - x_p^\star$ multiplied by a learned, state-dependent positive scaling,
\begin{equation}
  H_p(x_p) = \tfrac{1}{2}\,\kappa_p(e_p)\,\|e_p\|^2,
  \qquad
  \kappa_p = \mathrm{softplus}\big(N_{H_p}(e_p; w_{H_p})\big) + \delta,
  \quad \delta > 0,
  \label{eq:Hp}
\end{equation}
which has an isolated minimum at $x_p^\star$ and is locally convex there. Softplus ensures $\kappa_p$ remains a smooth continuous positive function. The regulator Hamiltonian has the same form, with one learned scaling per regulated coordinate,
\begin{equation}
  H_\ell(x_\ell) = \tfrac{1}{2}\sum_{i=1}^{n-2} \kappa_{\ell,i}(x_\ell)\, e_{\ell,i}^2,
  \qquad
  \kappa_\ell = \mathrm{softplus}\big(N_{H_\ell}(x_\ell; w_{H_\ell})\big) + \delta
  \in \mathbb{R}^{n-2},
  \label{eq:Hl}
\end{equation}
where $e_\ell := x_\ell - x_\ell^\star$; $H_\ell$ is absent when there are no regulated coordinates. The floor $\delta$ makes both energies grow at least quadratically, so the network cannot flatten them far from $x^\star$, and every regular level set of $H_p$ is a bounded closed curve around $x_p^\star$, and hence a candidate orbit.

\paragraph{Damping.}
$R_{pp}$ must change sign with $\Phi$ and vanish only on the orbit \eqref{eq:pumpdamp}, and $R_{\ell\ell}$ must be positive semidefinite \eqref{eq:Rblock}. We therefore scale a positive learned gain by $\Phi$ itself, and give the regulated block a positive diagonal,
\begin{align}
  R_{pp}(x) &= \alpha_{pp}\,\Phi(x_p)\,\mathrm{diag}\big(K_{pp}(x)\big),
  & K_{pp}(x) &= \mathrm{softplus}\big(N_{R_p}(x; w_{R_p})\big),
  \label{eq:Rpp} \\
  R_{\ell\ell}(x_\ell) &= \alpha_{\ell\ell}\,\mathrm{diag}\big(K_{\ell\ell}(x_\ell)\big),
  & K_{\ell\ell}(x_\ell) &= \mathrm{softplus}\big(N_{R_\ell}(x_\ell; w_{R_\ell})\big),
  \label{eq:Rll}
\end{align}
so that $R_{pp}\Phi = \alpha_{pp}\Phi^2 \mathrm{diag}(K_{pp}) \succeq 0$, with equality only when $\Phi = 0$. With $R_{p\ell} = 0$, $R_d$ is block-diagonal and \eqref{eq:Rblock} holds. The gains $\alpha_{pp}, \alpha_{\ell\ell} > 0$ can adjust the convergence rate after training.

\paragraph{Interconnection.}
$J_d$ must be skew-symmetric, exchange no energy between the partitions, and have $j_{12} \neq 0$ \eqref{eq:energycut}. A single network gives all its learned entries, $N_J(x; w_J) = \mathrm{col}(z, v, t)$, with $z \in \mathbb{R}$, $v \in \mathbb{R}^{n-2}$, and $t$ the entries of a strictly upper-triangular matrix $T$. Skew-symmetry of the diagonal blocks is built in: $J_{pp}$ has off-diagonal entries $\pm j_{12}$ with $j_{12} = \sigma\,\mathrm{softplus}(z)$, and $J_{\ell\ell} = T - T^\top$. The sign $\sigma \in \{\pm 1\}$ fixes the direction of rotation along the orbit and is set by the task, so $j_{12} \neq 0$ for any weights. For the coupling, we ensure $J_{\ell p} = -J_{p\ell}^\top$ and take
\begin{equation}
  J_{p\ell}(x) = S(x_p)\, v^\top(x),
  \qquad
  S(x_p) = \begin{bmatrix} 0 & 1 \\ -1 & 0 \end{bmatrix} \nabla H_p(x_p).
  \label{eq:Jpl}
\end{equation}
Since $S$ is orthogonal to $\nabla H_p$, $\nabla^\top H_p\, J_{p\ell} = (\nabla^\top H_p S)\, v^\top = 0$, and \eqref{eq:energycut} holds for any $v$.

\paragraph{Stability assumptions and exactness on the target orbit.}
Of the remaining assumptions of \cite[Prop.~2]{yi_orbital_2020}, H4 and the local convexity in H5 hold by construction. H3 and the extent of the convex region in H5 are not enforced: they are sufficient conditions for stability of the target dynamics, which the closed loop follows only up to the matching residual, so we verify stability of the realised closed loop directly (\S\ref{sec:training}).
On the target orbit, the learned damping, regulator and coupling terms drop out, since $R_{pp}$ vanishes with $\Phi$, $\nabla H_\ell$ vanishes at $x_\ell^\star$, and $J_{\ell p}\nabla H_p = 0$ by \eqref{eq:Jpl}, so the target dynamics on $\mathcal{A}$ depend on $H_p$ and $j_{12}$ alone.
When these are learned, the realised orbit matches $\mathcal{A}$ to within the residual there, which training drives towards zero; when both are fixed by the task and the kinematics, matching holds exactly on $\mathcal{A}$ for any weights, and for a VHC the control law reproduces the unique input that holds the constraint.

\subsection{Loss}
\label{sec:loss}
The loss combines one matching term with one task term per partition; no further terms are needed, since the architecture enforces the structure and periodicity comes from the level sets of $H_p$.
Unlike regulation, where the target is the minimum of $H_d$ and the networks can be fitted pointwise by collocation \cite{sanchez-escalonilla_robust_2024}, convergence to an orbit under approximate matching is a property of trajectories rather than individual states, and when $H_p$ is learned, which of its level sets has the required property is revealed only by simulation.
Training therefore uses closed-loop rollouts: from $B$ initial conditions $x^{(b)}(0)$, the plant \eqref{eq: control affine} under the control law \eqref{eq: u general} is integrated to give states $x^{(b)}_k := x^{(b)}(t_k)$, $k = 0,\dots,K$, and every term of the loss is evaluated along them.

\paragraph{Matching.}
The matching residual is the left-hand side of \eqref{eq:matching},
\begin{equation}
  \eta(x) := g^\perp(x)\big[f(x) - f_d(x)\big] \in \mathbb{R}^{n-m}.
  \label{eq:residual}
\end{equation}
Each row is scaled by a characteristic magnitude, giving $\tilde\eta$, so that rows with different units are weighted comparably, and the matching loss $\mathcal{L}_\eta$ is the mean of $\|\tilde\eta(x^{(b)}_k)\|^2$ over all rollout states.

\paragraph{Task.}
The task terms ask that each rollout end near the target orbit. They are evaluated only on a terminal window $\mathcal{W}$ of each rollout, since penalising the transient would demand unrealistically fast convergence for an underactuated system:
\begin{equation}
  \mathcal{L}_p = \frac{1}{B|\mathcal{W}|}\sum_{b}\sum_{k\in\mathcal{W}}
  d\big(x^{(b)}_{p,k}\big),
  \qquad
  \mathcal{L}_\ell = \frac{1}{B|\mathcal{W}|}\sum_{b}\sum_{k\in\mathcal{W}}
  \big\|x^{(b)}_{\ell,k} - x_\ell^\star\big\| .
  \label{eq:Ltask}
\end{equation}
Here $d$ measures distance from the target orbit: when the orbit is prescribed in the structure, $d = |\Phi(x_p)|/H_p^\star$; when it is specified through the loss, $d$ compares the corresponding physical quantity, such as the oscillation amplitude, with its target (\S\ref{sec:orbitspec}).
The total loss is $\mathcal{L} = \lambda_\eta\mathcal{L}_\eta + \lambda_p\mathcal{L}_p + \lambda_\ell\mathcal{L}_\ell$, with weights $\lambda_\eta, \lambda_p, \lambda_\ell > 0$.

\subsection{Training and verification}
\label{sec:training}
Initial conditions are sampled on both sides of the target orbit, so that training covers both pumping and damping; the ranges are given with each example. The closed loop is integrated with a fixed-step fourth-order Runge--Kutta scheme and the loss $\mathcal{L}$ is backpropagated through the solver. The weights are Xavier-initialised and optimised with AdamW and an exponentially decaying learning rate.

Since matching is only approximate, stability is verified on the trained closed loop itself, through its nontrivial Floquet multipliers $\mu_i$: the realised orbit is locally exponentially stable when every nontrivial one satisfies $|\mu_i| < 1$ \cite{khalil2002nonlinear}.
We report these multipliers for every example, together with convergence from initial conditions outside the training region.

\section{Results}
We first test NEPD on two tasks from \cite{yi_orbital_2020} posed directly in partitioned coordinates, then on a Pendubot task posed through a static VHC, all with width-32 neural networks. The cart-pole tests loss-defined orbit selection and post-training retuning; the induction motor tests a structure-prescribed orbit with a full partition; and the Pendubot tests stabilisation when exact matching is unavailable away from the target orbit. Code is provided at https://github.com/ombrook/Neural-Energy-Pumping-Damping.

\subsection{Cart-pole: Learning a controller from a target amplitude}
\label{sec:cartpole}
The cart-pole tests whether NEPD can learn an orbit from a target amplitude alone, reproduce the behaviour of analytical EPD, generalise beyond its training region, and be retuned after training.
We use the normalised model of \cite{yi_orbital_2020},
\begin{equation}
  \dot\theta = \omega, \qquad \dot\omega = \sin\theta - u\cos\theta,
  \label{eq:cartpole}
\end{equation}
with $\theta = 0$ upright, $u$ the pivot acceleration, $x = x_p = (\theta,\omega)$, and target amplitude $\theta^\star = \pi/4$, so the only matching condition is the kinematic row.
$H_p$ takes the form \eqref{eq:Hp} with arbitrary $H_p^\star = 0.5$ and $\sigma = +1$, and $d$ in \eqref{eq:Ltask} is the squared error between the peak $|\theta|$ over $\mathcal{W}$ and $\theta^\star$.
Training initial conditions are $\theta_0 \in \pm[0.1\pi, 0.3\pi]$, $\omega_0 = 0$, the range used for the local analytical design in \cite{yi_orbital_2020}, and we use a window $\mathcal{W}$ of 40\% and rollouts of 3 periods.

\begin{figure}[t]
  \centering
  \includegraphics[width=0.8\linewidth]{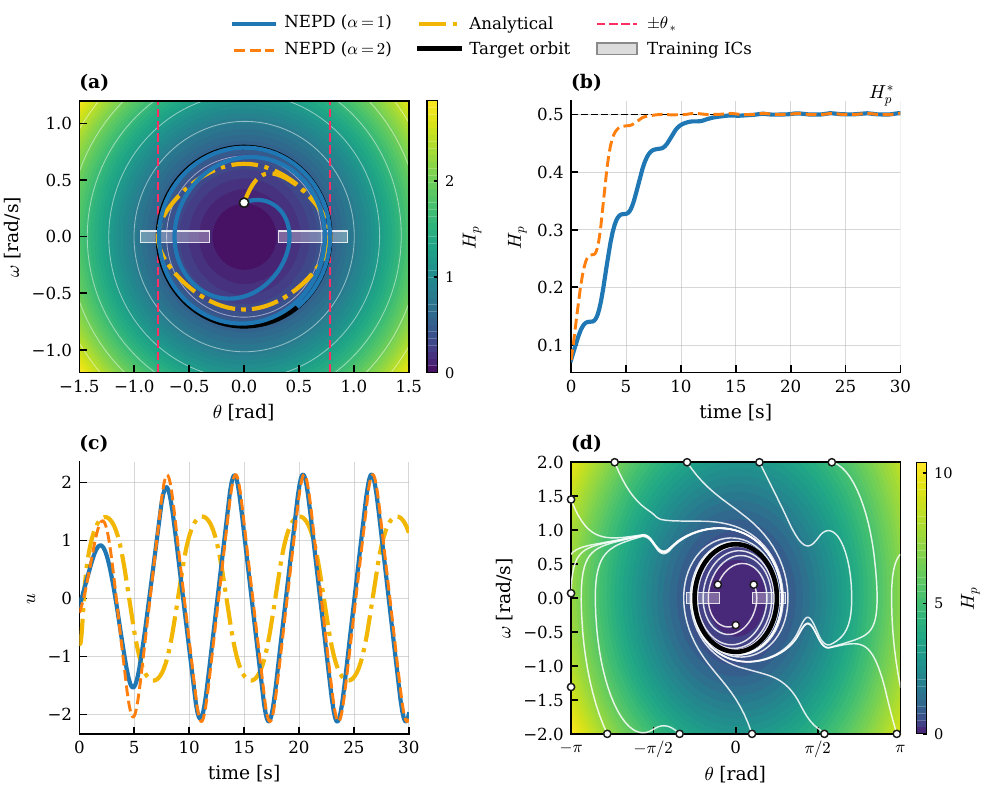}
  \caption{NEPD on the cart-pole. (a) Phase portrait over the learned $H_p$, with the analytical EPD controller \cite{yi_orbital_2020}. (b) $H_p$ for $\alpha_{pp} = 1, 2$. (c) Control input. (d) Trajectories from 15 initial conditions outside the training set (boxes), with $|u| \le 5$.}
  \label{fig:cartpole}
\end{figure}

Fig.~\ref{fig:cartpole}a shows the NEPD trajectory settling onto the target oscillation between $\pm\theta^\star$, which lies on the level set $H_p = H_p^\star$ of the learned energy, and Fig.~\ref{fig:cartpole}b shows $H_p$ converging to $H_p^\star$.
On the orbit, the RMS matching residual is $1.6\times10^{-3}$, corresponding to $0.3\%$ of the RMS angular velocity, and the nontrivial Floquet multiplier is $\mu = 0.056$.
The analytical EPD controller, shown as a qualitative reference, settles at the same amplitude, but the amplitude does not fix the orbit: NEPD settles on a different one, with a higher peak $\omega$ (Fig.~\ref{fig:cartpole}a) and a larger, higher-frequency input (Fig.~\ref{fig:cartpole}c).

Fig.~\ref{fig:cartpole}d demonstrates the learned controller generalises well beyond the training region, which we argue is due to the pH structure extending across the whole domain. 
For 15 initial conditions outside the training set, all trajectories converge to the target orbit, whose amplitude exceeds $\theta^\star$ by $0.16\%$; the sharp bends come from saturating $|u| \le 5$ as the pivot loses authority at $\theta = \pm\pi/2$.
Finally, doubling $\alpha_{pp}$ after training roughly halves the settling time (Fig.~\ref{fig:cartpole}b).
If the contraction onto the orbit came entirely from $R_{pp}$, this would square $\mu$, giving $0.056^2 = 0.0031$; the measured value agrees, so the residual has a negligible effect on convergence.

\subsection{Induction motor: Full partition}
\label{sec:im}
The induction motor uses the full partitioned structure and specifies the orbit by prescribing $H_p$ (\S\ref{sec:orbitspec}).
We consider speed regulation of the current-fed motor of \cite{yi_orbital_2020},
\begin{equation}
  \dot\psi_r = -R_r\psi_r + \omega\mathbf{J}\psi_r + R_r u, \qquad
  \dot\omega = u^\top\mathbf{J}\psi_r, \qquad
  \mathbf{J} := \begin{bmatrix} 0 & -1 \\ 1 & 0 \end{bmatrix},
  \label{eq:im}
\end{equation}
with rotor flux $\psi_r \in \mathbb{R}^2$, speed $\omega$, rotor resistance $R_r$, and stator current $u \in \mathbb{R}^2$.
The task is to rotate the flux at radius $\beta^\star$ while holding $\omega$ at $\omega^\star$, so $x_p = \psi_r$, $x_\ell = \omega$, and we prescribe $H_p = \|\psi_r\|$, $H_p^\star = \beta^\star$, smooth except at $\psi_r = 0$, where the flux angle is undefined, as in \cite{yi_orbital_2020}.
The input reaches both flux rows, so the only matching condition is the speed row, through which $\omega$ is regulated; the radial pumping $R_{pp} = \alpha_{pp}\Phi K_{pp} I$ adds nothing to it.
We use $\sigma = -1$, consistent with the flux rotating at $\omega^\star > 0$, and train from $\psi_{r,0} \in [-1,1]^2$, $\omega_0 \in [3,7]$, with $\beta^\star = 1$, $\omega^\star = 5$, a window of 30\% and rollouts of 12 periods.

\begin{figure}[t]
  \centering
  \includegraphics[width=0.85\linewidth]{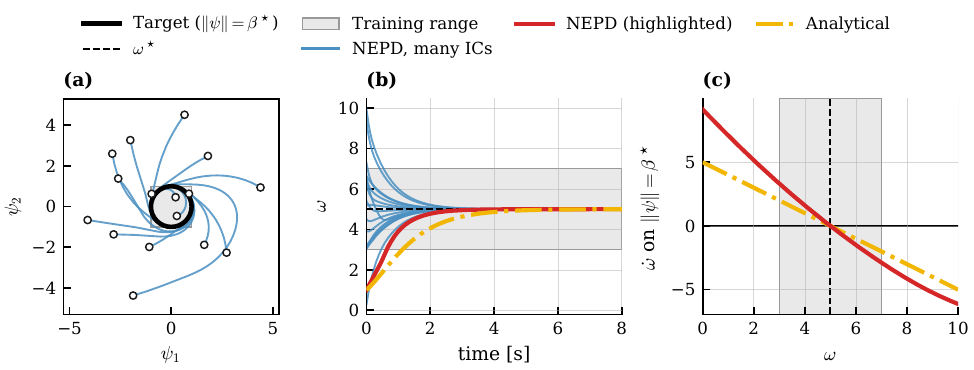}
  \caption{NEPD on the induction motor, with analytical EPD controller. (a) Flux and (b) speed from initial conditions inside and outside the training range. (c) Speed law  on the target circle $\|\psi_r\| = \beta^\star$.}
  \label{fig:im}
\end{figure}

Fig.~\ref{fig:im}a shows the flux converging onto the target circle, including from initial conditions over four times the training radius, and Fig.~\ref{fig:im}b shows the speed settling at $\omega^\star$ within about $3$\,s from initial speeds between $0$ and $10$, well outside the training band, alongside the analytical EPD controller.
The settling time can be adjusted after training, here through $\alpha_{pp}$ and $\alpha_{\ell\ell}$ separately.
On the orbit, the matching residual is $1.46 \times 10^{-3}$ RMS, a $0.004\%$ relative error in $\omega^\star$, and the nontrivial Floquet multipliers are $2.1 \times 10^{-7}$ and $0.143$, for $\|\psi_r\|$ and $\omega$ respectively, confirming local exponential stability under approximate matching.
Fig.~\ref{fig:im}c shows the closed-loop $\dot\omega$ as a function of $\omega$, evaluated at $\psi_r = (\beta^\star, 0)$ on the target circle, with the analytical law of \cite{yi_orbital_2020} for reference. It is positive below $\omega^\star$, negative above and zero only at $\omega^\star$, well beyond the training band, so the speed is driven to $\omega^\star$ from either side.

\subsection{Pendubot VHC: Stabilisation when exact matching is not possible}
\label{sec:pendubot}
This example applies NEPD to a static-VHC task, for which exact matching is impossible away from the target orbit (\S\ref{sec:intro}).
We stabilise Case~1 of \cite{freidovich_periodic_2008}, to which we refer for the model and parameters: with $q_a$ the actuated shoulder angle and $\theta$ the unactuated elbow angle, the VHC $\varphi(\theta) = -\pi/2 + \theta/2$ couples the two links about the downward equilibrium, and the target orbit of the reduced dynamics passes through $(\theta,\omega) = (0.5, 0)$.
We use the partition of \S\ref{sec:VHC}: $x_p = (\theta,\omega)$ with $H_p = E$ \eqref{eq:reduced_energy},
and $x_\ell = (\rho,\dot\rho)$ with $x_\ell^\star = 0$.
Since $H_p$ is prescribed, all kinematic rows are matched exactly: $j_{12}$ takes its closed form with zero damping on these rows (\S\ref{sec:orbitspec}), the scalings in \eqref{eq:Hl} take $\rho$ only, and $J_{p\ell} = 0$, since by \eqref{eq:Jpl} its columns lie along $S$, which enters the $\theta$ row.
Only the dynamic row coupling $\dot\omega$ and $\ddot\rho$ is learned, through $K_{pp}$, $H_\ell$ and $R_{\ell\ell}$, a window of 65\% and rollouts of 3 periods.
The resulting controller performs both parts of the task in a single energy-based law: damping $H_\ell$ makes the VHC manifold attractive, while pumping and damping $H_p$ selects the target orbit within it, two steps that many VHC controllers perform separately (\S\ref{sec:intro}).

\begin{figure}[t]
    \centering
    \includegraphics[width=0.99\linewidth]{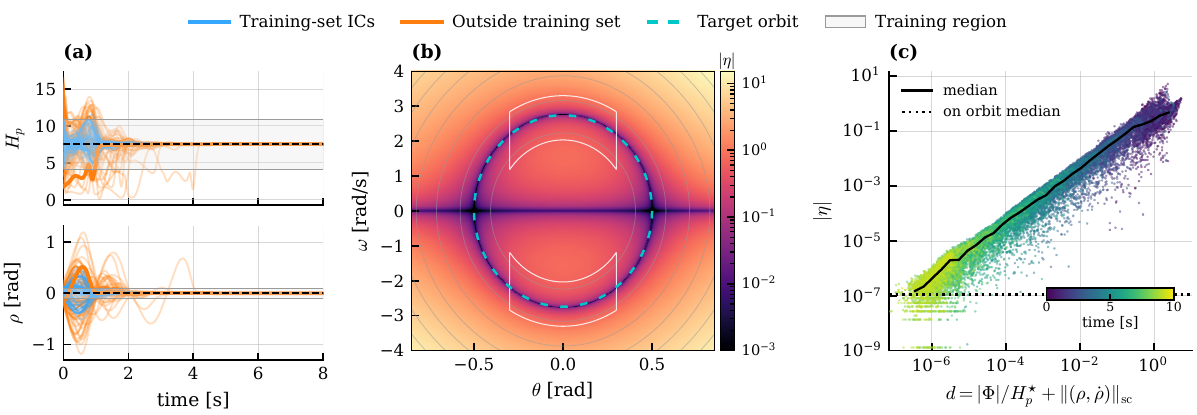}
    \caption{NEPD for a Pendubot VHC. (a) Convergence of $H_p$ and $\rho$ from initial conditions inside and outside the training ranges (shaded band). (b) Matching residual $|\eta|$ on the VHC manifold $\rho =0$, decreasing towards the target orbit; with the training initial conditions outlined. (c) $|\eta|$ decreasing with distance $d$ to the target orbit along simulated trajectories, coloured by time; the dashed line shows median on orbit value at float32 precision.}
    \label{fig:Pendubot}
\end{figure}

Fig.~\ref{fig:Pendubot}a shows $H_p$ converging to $H_p^\star$ and the constraint error $\rho$ to zero, both from inside the training ranges and from outside them.
The nontrivial Floquet multipliers are $0.054 \pm 0.114i$ and $1.8\times10^{-5}$, so the orbit is locally exponentially stable. Fig.~\ref{fig:Pendubot}b shows the matching residual on the VHC manifold ($\rho = 0$).
Exact matching across the whole VHC would force the holding input \eqref{eq:holding} across all the manifold, under which $H_p$ is conserved and no particular orbit is selected; to pump or damp $H_p$ towards $H_p^\star$, the controller must depart from it, and this departure is the residual $\eta$.
The mismatch is therefore what allows convergence to the specific orbit: it is confined to the single dynamic row, since the kinematic rows remain exact, and it shrinks with distance to the orbit, vanishing on $\mathcal{A}$ for any weights, where the controller reproduces the holding input exactly.

Fig.~\ref{fig:Pendubot}c shows how the residual behaves along closed-loop trajectories, decreasing proportionally (log--log slope $0.97$) with their distance $d$ to the orbit. The colouring by time shows that $\eta$ decays over the transient, reaching approximately $10^{-7}$ near the orbit in float32 precision.
The realised closed loop therefore approaches the port-Hamiltonian target dynamics as it converges, so near the orbit its behaviour is governed by the designed pumping and damping, and the mismatch acts only as a perturbation that decays with the transient.
Exact matching is thus not required for stabilisation in this example: it enables convergence to the specific target amplitude, rather than just the VHC manifold, with trajectories converging from both inside and outside the training region (Fig.~\ref{fig:Pendubot}a), and the residual vanishing as they do. NEPD thus retains an interpretable energy-based structure for a task with no exact matching solution.

\section{Conclusion}
\label{sec:conclusion}
We proposed Neural Energy Pumping-Damping, a passivity-inspired architecture in which neural networks learn approximate solutions to the EPD matching conditions, while the partitioned port-Hamiltonian structure promotes periodic behaviour. This structure fixes where the target dynamics pump and damp energy over the whole state space, and in all three examples the learned controllers converge from initial conditions well beyond their training regions. They also remain interpretable as energy pumping and damping, with a convergence rate that can be retuned after training by scaling the pumping and damping gains.
For a static VHC, exact matching is not possible away from the target orbit, since the input that keeps the manifold invariant is unique \cite{mohammadi_dynamic_2018}. Our structure ensures every learned term vanishes on the orbit, so NEPD reproduces this input exactly there, while the matching residual shrinks as trajectories approach it. 

NEPD offers a middle ground between a formal convergence certificate and purely empirical convergence for orbital stabilisation: the architecture guarantees the target EPD structure at every state, the matching conditions are satisfied only approximately, and Floquet multipliers can verify local exponential stability of the target orbit. Learned controllers for orbital stabilisation therefore need not discard the structure that makes analytical designs interpretable. Retaining the port-Hamiltonian structure allowed NEPD to generalise beyond its training data, and to stabilise orbits even where no exact matching solution exists.

\newpage
\subsection*{Generative AI Use}
Generative AI tools were used for improving usability of the original code, generating figures, and readability of the final draft. The authors edited, reviewed, and verified all AI-assisted content and take responsibility for the final content of the paper.

\bibliographystyle{ieeetr}  
\bibliography{Paper_3_New3} 


\end{document}